\documentclass[11pt]{article}

\usepackage[preprint]{acl}
\usepackage{times}
\usepackage{latexsym}
\usepackage[T1]{fontenc}
\usepackage[utf8]{inputenc}
\usepackage{microtype}
\usepackage{inconsolata}
\usepackage{amsmath}
\usepackage{booktabs}
\usepackage{multirow}
\usepackage{graphicx}
\usepackage{xcolor}
\usepackage{tikz}
\usetikzlibrary{arrows.meta,decorations.pathreplacing}
\usepackage{enumitem}
\setlist{itemsep=1pt,topsep=3pt}

\newcommand{\eot}{\textsc{eot}}
\newcommand{\intr}{\textsc{int}}

\definecolor{tbA}{HTML}{3B75AF}
\definecolor{tbB}{HTML}{E1812C}
\definecolor{tbBlight}{HTML}{F3C79C}
\definecolor{tbNeg}{HTML}{C0392B}
\definecolor{tbPos}{HTML}{2E8B57}
\definecolor{tbPosLight}{HTML}{DDF1E4}
\definecolor{tbLane}{HTML}{F2F2F2}
\definecolor{tbGray}{HTML}{8C8C8C}

\title{TurnBench (v1) Can Be Solved Without Predicting Turn-Taking:\\ Lessons for Turn-Taking Benchmarks}

\author{Gabriel Skantze \\
  KTH Royal Institute of Technology, Stockholm, Sweden \\
  \texttt{skantze@kth.se}}

\begin{document}
\maketitle

\begin{abstract}
TurnBench is a recent benchmark for end-of-turn (\eot{}) and interruption (\intr{}) detection. We show that under its original scoring (now v1), near-perfect scores are possible without predicting turn-taking: causal rules on voice activity reach recall of 0.984 (\eot{}) and 0.997 (\intr{}) under the false-positive ceiling (0.965 and 0.978 with held-out selection and a margin), while a predictive model, the TurnBench voice activity projection (VAP) baseline, adds little. Because systems observe both speakers and windows stay open for up to 3\,s, turn ends can be detected once the other speaker talks, and interruptions once the listener has talked long enough. The scoring also allows many predictions per event, caps false positives per span, and ignores latency. A stricter event-based variant removes these shortcuts but adds another: positives and negatives are filtered differently, so a voice-activity gate doubles VAP's score. We instead propose scoring probabilities at fixed decision points, filtering both classes identically, with threshold-free metrics. Current voice activity is then close to chance and VAP reaches an AUC of 0.80 (\eot{}) and 0.76 (\intr{}), but recent talk time and speech probabilities remain informative. From these findings we derive suggestions for turn-taking benchmarks; the TurnBench authors have adopted the protocol.
\end{abstract}

%-------------------------------------------------------------------------------
\section{Introduction}

Conversational systems need to know when the user has finished speaking and when they are trying to take the floor. Humans manage turn-taking with remarkable precision: gaps between turns are typically around 200\,ms, shorter than the time needed to plan an utterance, which implies that listeners predict upcoming turn ends rather than merely reacting to silence \citep{sacks1974,levinson2015timing,heldner2010pauses}. Spoken dialogue systems have traditionally relied on silence thresholds, and a long line of work has aimed to replace them with models that predict turn-taking from the ongoing speech \citep{raux2009fsm,meena2014timing,skantze2017lstm,ekstedt2020turngpt,ekstedt2022vap,inoue2024realtime}; see \citet{skantze2021review} for a review.

Progress in this area depends on evaluation protocols that reward prediction. A newly released benchmark, \textbf{TurnBench} \citep{turnbench}, frames turn-taking as event detection on continuous audio: a system streams through a conversation and commits end-of-turn (\eot{}) and interruption (\intr{}) events, which are matched against human annotations within time windows, and systems are ranked by recall at a fixed false-positive ceiling. TurnBench has been accepted at IEEE SLT 2026, and its public leaderboard has already received 20 external submissions, many from companies building voice agents.\footnote{\url{https://turnbench.sesame.com/}, accessed 2 December 2026.} It is therefore likely to become a reference point for the field.

In this paper we show that the current TurnBench scoring\footnote{That is, the scoring of the original release (public code at commit 38a6f87), which the TurnBench authors now call v1 and keep as a legacy track. Their v2 adopts the decision-point protocol of Section~\ref{sec:decision}.} does not require prediction: systems that only react to voice activity reach scores in the range of the best leaderboard entries. The main problem is that a system observes the audio of both speakers while it makes its decisions, and the scoring accepts decisions made after the other speaker has acted. A turn end can thus be detected once the other speaker starts talking, and an interruption once the listener has kept talking long enough. In a dialogue system, however, the system is itself the other speaker, and these actions are the outcome of the decision it has to make. Rules that wait for the other speaker score far higher than a predictive model on its own, and adding the model to the rules does not raise recall. Since latency is not ranked, responding a second late is not penalised either. A high score therefore does not show that a system can anticipate when the user is about to finish speaking or to take the floor, which a spoken dialogue system needs in order to respond without long gaps and without talking over the user. The problem lies in the scoring rather than in the data: on the same audio and annotations, the decision-point protocol we propose removes the reactive shortcuts. Our contributions are:
\begin{enumerate}
  \item An analysis of how the scoring rewards reacting to turn-taking events after they have happened (Section~\ref{sec:vulnerabilities}).
  \item Experiments showing that causal rules on voice activity reach above 0.98 recall within the false-positive ceiling (above 0.96 when selected on held-out conversations with a margin), and that adding the TurnBench VAP baseline lowers latency but does not raise recall (Section~\ref{sec:experiments}).
  \item An analysis of a stricter event-based variant, which introduces a new shortcut because positives and negatives are filtered differently (Section~\ref{sec:variant}).
  \item A decision-point protocol for both tasks, with reference results for a predictive model and for voice-activity baselines (Section~\ref{sec:decision}).
  \item Suggestions for designing turn-taking benchmarks (Section~\ref{sec:discussion}).
\end{enumerate}
The TurnBench authors have confirmed these issues and have adopted the decision-point protocol as TurnBench v2 (Section~\ref{sec:discussion}). Because the problems arise from general design choices rather than from TurnBench's data, we also draw lessons for other turn-taking benchmarks. Our own results are on the development set, since test labels are private; the TurnBench authors reproduced the rules on the test set, and we did not submit any of our systems to the leaderboard.

%-------------------------------------------------------------------------------
\section{Background}
\label{sec:background}

\paragraph{Tasks.} \emph{End-of-turn detection} (\eot{}) asks when the current speaker has finished their turn, so that a system can respond. \emph{Interruption detection} (\intr{}) asks whether a listener's sound during the speaker's turn is an attempt to take the floor, as opposed to a backchannel or other non-floor-taking sound; a system uses it to decide whether to stop speaking when the user barges in.

\paragraph{Predictive turn-taking models.} Rather than waiting for silence, predictive models continuously estimate how the conversation will unfold \citep{skantze2017lstm,ekstedt2020turngpt}. Voice Activity Projection (VAP) \citep{ekstedt2022vap,inoue2024realtime} is trained in a self-supervised way on two-channel dialogue audio to predict both speakers' voice activity over the next 2\,s. The resulting probability that each speaker will be active in the near future ($p_\text{now}$) can be used to predict shifts, holds, backchannels and interruptions without task-specific labels \citep{ekstedt2022prosody}. TurnBench's VAP baseline, fine-tuned on its 104-hour training set, was the best published baseline on both tasks (test recall 0.845 for \eot{} and 0.945 for \intr{}), applied with a single threshold per task \citep{turnbench}. We use its published probabilities as our predictive model throughout. Like any TurnBench system, VAP observes both speakers; at points where both are silent, however, its output reflects anticipation.

\paragraph{Evaluation.} Turn-taking models have typically been evaluated at decision points, such as mutual silences, where the model has to separate turn shifts from holds, using balanced accuracy or F1 \citep{skantze2017lstm,ekstedt2020turngpt,ekstedt2022vap,ekstedt2022prosody}. Event-based metrics instead match predicted event times to reference events within tolerance windows, as in sound event detection \citep{mesaros2016metrics}. They capture continuous operation, but their outcome depends heavily on how windows are defined, how multiple predictions are treated, and which regions are scored. More generally, benchmarks can contain shortcuts that allow high scores without the intended competence \citep{gururangan2018artifacts,geirhos2020shortcut}.

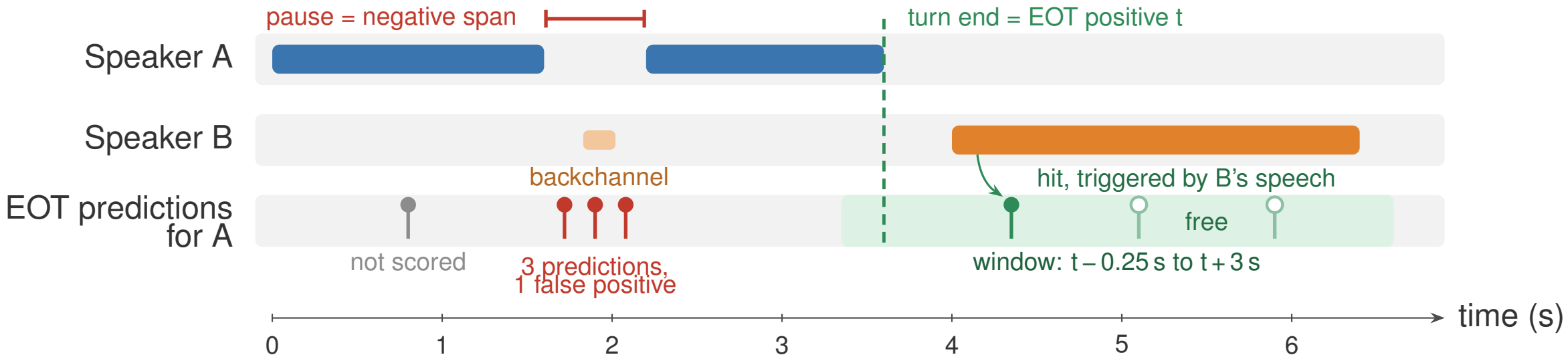
\begin{figure*}[t]
\centering
\begin{tikzpicture}[x=1.68cm,y=0.8cm,font=\sffamily\small]
  % lanes
  \foreach \y in {1.5,0.5,-0.5} \fill[tbLane,rounded corners=2pt] (-0.1,\y-0.32) rectangle (6.9,\y+0.32);
  \node[anchor=east,text=black!80] at (-0.15,1.5) {Speaker A};
  \node[anchor=east,text=black!80] at (-0.15,0.5) {Speaker B};
  \node[anchor=east,text=black!80,align=right] at (-0.15,-0.5) {EOT predictions\\[-2pt]for A};
  % window
  \fill[tbPosLight,rounded corners=2pt] (3.35,-0.82) rectangle (6.6,-0.18);
  % speech
  \fill[tbA,rounded corners=2pt] (0,1.32) rectangle (1.6,1.68);
  \fill[tbA,rounded corners=2pt] (2.2,1.32) rectangle (3.6,1.68);
  \fill[tbBlight,rounded corners=1.5pt] (1.83,0.38) rectangle (2.02,0.62);
  \node[font=\sffamily\scriptsize,text=tbB!80!black] at (1.925,0.05) {backchannel};
  \fill[tbB,rounded corners=2pt] (4.0,0.32) rectangle (6.4,0.68);
  % negative span
  \draw[tbNeg,line width=1pt,{Bar[width=5pt]}-{Bar[width=5pt]}] (1.6,2.0) -- (2.2,2.0);
  \node[tbNeg,anchor=east,font=\sffamily\scriptsize] at (1.52,2.0) {pause = negative span};
  % positive
  \draw[tbPos,line width=0.9pt,dash pattern=on 3pt off 2pt] (3.6,2.0) -- (3.6,-0.85);
  \node[tbPos,anchor=west,font=\sffamily\scriptsize] at (3.66,2.0) {turn end = EOT positive t};
  \node[tbPos!70!black,font=\sffamily\scriptsize] at (4.97,-1.0) {window: t\,\textminus\,0.25\,s to t\,+\,3\,s};
  % predictions
  \foreach \x in {1.72,1.9,2.08} {\draw[tbNeg,line width=1pt] (\x,-0.72) -- (\x,-0.33); \fill[tbNeg] (\x,-0.3) circle (2.2pt);}
  \node[tbNeg,font=\sffamily\scriptsize,align=center] at (1.9,-1.2) {3 predictions,\\[-3pt]1 false positive};
  \draw[tbGray,line width=1pt] (0.8,-0.72) -- (0.8,-0.33); \fill[tbGray] (0.8,-0.3) circle (2.2pt);
  \node[tbGray,font=\sffamily\scriptsize] at (0.8,-1.0) {not scored};
  \draw[tbPos,line width=1pt] (4.35,-0.72) -- (4.35,-0.33); \fill[tbPos] (4.35,-0.3) circle (2.2pt);
  \foreach \x in {5.1,5.9} {\draw[tbPos!55,line width=1pt] (\x,-0.72) -- (\x,-0.33); \draw[tbPos!55,fill=white,line width=0.8pt] (\x,-0.3) circle (2.2pt);}
  \draw[-{Stealth[length=4pt]},tbPos,line width=0.6pt] (4.15,0.32) to[bend right=25] (4.3,-0.2);
  \node[tbPos!80!black,font=\sffamily\scriptsize] at (5.5,-0.5) {free};
  \node[tbPos!80!black,font=\sffamily\scriptsize,anchor=west] at (4.42,0.0) {hit, triggered by B's speech};
  % axis
  \draw[-{Stealth[length=4pt]},black!70] (0,-1.7) -- (6.9,-1.7) node[right,text=black!80] {time (s)};
  \foreach \x in {0,1,...,6} \draw[black!70] (\x,-1.65) -- (\x,-1.75) node[below,font=\sffamily\scriptsize,text=black!80] {\x};
\end{tikzpicture}
\caption{Schematic of the TurnBench \eot{} scoring for speaker A. Several predictions in one negative span count as one false positive; predictions outside scored spans are not counted; the earliest prediction in the positive window counts, and the window stays open after speaker B has started speaking, so a prediction triggered by B's speech is a hit.}
\label{fig:schematic}
\end{figure*}

%-------------------------------------------------------------------------------
\section{The TurnBench evaluation and its shortcuts}
\label{sec:turnbench}
\label{sec:vulnerabilities}

We describe TurnBench as implemented in its public v1 scoring code (commit 38a6f87). The benchmark contains 154 studio-recorded two-party conversations (about 30 hours) with one audio channel per speaker. The development split (7.3 hours, 38 conversations) has public labels; the labels of the test split (22.9 hours) are withheld.

\paragraph{Gold events.} Each channel is annotated by three annotators; a consensus event requires two of them to agree on the label, with boundaries within 0.2\,s, and regions without a majority are excluded from scoring. A turn-segment end of speaker $S$ is an \eot{} \emph{positive} if the other speaker's next turn starts before $S$ resumes, or if the other speaker is already mid-turn; otherwise the silence until $S$ resumes is a \emph{mid-turn pause}, which becomes an \eot{} \emph{negative span}. For \intr{}, onsets of floor-taking interruptions are positives, and backchannels and non-content sounds are negative spans. The development set has 1904 \eot{} positives, 1063 \eot{} negative spans, 347 \intr{} positives and 3733 \intr{} negative spans.

\paragraph{Scoring.} A submission lists the commit times of \eot{} and \intr{} events per conversation and speaker; that only past audio was used is affirmed by the submitter, not enforced. A positive at time $t$ is matched by the earliest unclaimed prediction in $[t-0.25, \min(t+3.0, t_\text{next})]$, where $t_\text{next}$ is the same speaker's next positive. A negative span $[a,b]$ counts as one false positive if any prediction falls in $[a-0.25, b]$. Predictions inside positive windows or outside scored regions are neither rewarded nor penalised. Per task, test submissions with a false-positive rate of at most 0.15 are ranked by recall; latency is reported but not ranked.

\paragraph{Shortcuts.} As noted in the introduction, a system receives the audio of both speakers, so the outcome of a turn-taking decision is recorded in the second channel before the scoring window closes. Five mechanisms make this easy to reach without prediction (Figure~\ref{fig:schematic}):
\begin{enumerate}[leftmargin=*]
  \item \textbf{Observing the other speaker's response.} The \eot{} window stays open for up to 3\,s after the other speaker starts talking, so a rule such as ``commit once the other speaker has spoken for $x$ seconds'' uses the other speaker's speech, which is the outcome itself, as evidence. For 68\% of the development \eot{} positives, the other speaker is already vocal when $S$ stops. For \intr{}, interruptions are sustained while most backchannels are short, so listener duration alone largely encodes the label.
  \item \textbf{Many predictions per event.} Only the earliest prediction in a window counts and later ones are not penalised, so a system can fire early and add later fallback predictions; by then, the other speaker has usually responded.
  \item \textbf{Capped and invisible false positives.} A negative span costs at most one false positive however many predictions it contains, and predictions outside scored spans, such as while the speaker is talking, cost nothing. The false-positive rate counts the pauses touched, not how often a system would interrupt.
  \item \textbf{A hard ceiling tuned on public labels.} Ranking by recall below a 0.15 ceiling rewards placing the operating point just under it, which public development labels make easy.
  \item \textbf{Latency is not ranked,} so fallbacks at 1--3\,s, of little use in a dialogue system, are not penalised.
\end{enumerate}

%-------------------------------------------------------------------------------
\section{Experiments under the TurnBench scoring}
\label{sec:experiments}

\paragraph{Voice activity and rules.} We run Silero VAD v5 \citep{silero} on each channel (32\,ms frames) and binarise it causally with tunable hysteresis thresholds, hangover and minimum speech duration. All rules are causal: an event is committed at the first moment its condition is met. The \eot{} rules for speaker $S$ fire after a silence timeout, once the other speaker has spoken for a minimum time, or after a later fallback timeout; an overlap trigger fires when the other speaker talks over $S$, and the silence timeout can be held while $S$ appears to keep the floor. The \intr{} rules fire when listener $X$ has vocalised for a minimum duration. Appendix~\ref{app:rules} gives the full rules and parameter ranges. We evaluate a single \eot{} timeout and a single \intr{} duration threshold, 10{,}000 random settings of the full rule set per task, and 10{,}000 settings with the VAP baseline as an extra trigger. The rules were developed on the development set: after a first sweep, we added triggers to recover missed turn ends and to remove false positives in long pauses. Split-half selection (below) therefore controls for the choice of parameters, but not for the design of the rules.

\paragraph{VAP baseline.} We use the published per-frame probabilities of the TurnBench VAP baseline \citep{turnbenchprobs} (50\,Hz; frame $i$ available at $(i+1)/50$\,s), with $1-p_\text{now}(S)$ as the probability that $S$'s turn is ending and $p_\text{now}(X)$ as the probability that $X$ is taking the floor. ``VAP alone'' uses TurnBench's threshold-crossing rule; ``VAP + rules'' adds a VAP threshold trigger to the rules.

\paragraph{Selection.} Following the leaderboard, we select the setting with the highest recall at a false-positive rate of at most 0.15. Since development labels are public, we also select on 19 of the 38 conversations and score on the other 19 (200 random splits).

\begin{table*}[t]
\centering
\small
\setlength{\tabcolsep}{5pt}
\begin{tabular}{llcccccc}
\toprule
 & & \multicolumn{4}{c}{Selected at FPR $\le$ 0.15} & \multicolumn{2}{c}{Selected at FPR $\le$ 0.08} \\
\cmidrule(lr){3-6}\cmidrule(lr){7-8}
Task & System & Recall & FPR & p50 latency & Hits / prediction & Recall & FPR \\
\midrule
\multirow{7}{*}{\eot{}}
 & Silence timeout (best single value) & 0.923 & 0.136 & 1084\,ms & 0.33 & 0.870 & 0.079 \\
 & Rules, in-sample & 0.984 & 0.132 & 702\,ms & 0.14 & 0.967 & 0.068 \\
 & Rules, held-out & 0.979 & 0.153 & 633\,ms & 0.12 & 0.965 & 0.089 \\
 & VAP alone (threshold rule) & 0.838 & 0.040 & 490\,ms & 0.20 & 0.838 & 0.040 \\
 & VAP alone, held-out & 0.831 & 0.057 & 452\,ms & -- & 0.834 & 0.051 \\
 & VAP + rules, in-sample & 0.984 & 0.135 & 441\,ms & 0.08 & 0.968 & 0.077 \\
 & VAP + rules, held-out & 0.979 & 0.156 & 375\,ms & 0.09 & 0.965 & 0.090 \\
\midrule
\multirow{7}{*}{\intr{}}
 & Listener duration (best single value) & 0.983 & 0.116 & 845\,ms & 0.04 & 0.983 & 0.078 \\
 & Rules, in-sample & 0.997 & 0.126 & 884\,ms & 0.05 & 0.988 & 0.073 \\
 & Rules, held-out & 0.987 & 0.143 & 777\,ms & 0.06 & 0.978 & 0.079 \\
 & VAP alone (threshold rule) & 0.965 & 0.124 & 849\,ms & 0.04 & 0.928 & 0.074 \\
 & VAP alone, held-out & 0.960 & 0.132 & 836\,ms & -- & 0.934 & 0.078 \\
 & VAP + rules, in-sample & 0.997 & 0.145 & 666\,ms & 0.03 & 0.991 & 0.074 \\
 & VAP + rules, held-out & 0.988 & 0.145 & 702\,ms & 0.04 & 0.982 & 0.079 \\
\bottomrule
\end{tabular}
\caption{TurnBench scoring on the development set, with the best setting selected under the leaderboard's false-positive ceiling of 0.15 (left) and under a stricter budget of 0.08 (right; latency and hits per prediction are for 0.15). ``Rules'' use voice activity only (10{,}000 random settings per task); ``VAP + rules'' add a random VAP trigger. Held-out: selected on 19 conversations and scored on the other 19, mean over 200 splits (5--95\% range of held-out recall: 0.971--0.987 for \eot{} rules, 0.976--1.000 for \intr{} rules). The budget applies to selection, so held-out FPR can exceed it. Hits per prediction: share of committed predictions matched to a positive.}
\label{tab:v1}
\end{table*}

\paragraph{Results.} Rules on voice activity alone reach a recall of 0.984 for \eot{} and 0.997 for \intr{} in-sample within the 0.15 ceiling, and 0.979 and 0.987 held out (Table~\ref{tab:v1}). On the public leaderboard, the best test recall is 0.983 for \eot{} (FPR 0.065) and 0.991 for \intr{} (FPR 0.073), and the VAP baseline scores 0.845 and 0.945 on test, in line with our development results for VAP alone. The TurnBench authors re-implemented our rules from our description, tuned them on the development set and applied them, frozen, to the test set; they obtained a recall of 0.971 for \eot{} and 0.988 for \intr{} (personal communication), so reactive rules would rank among the top entries on both tasks, far above the published baselines. A single listener-duration threshold already reaches 0.983 \intr{} recall. Held out, settings chosen just under the ceiling tend to exceed it (mean FPR 0.153 for \eot{} rules, within the ceiling in 53\% of splits), so a submitter would select with a margin: under a budget of 0.08, held-out recall is still 0.965 for \eot{} and 0.978 for \intr{}, far above VAP alone (0.834 and 0.934).

Only 14\% of the predictions of the best \eot{} rules, and 5\% for \intr{}, are matched to a positive; the rest fall outside scored spans or in spans already charged a false positive. Nearly all turn ends are detected through the other speaker's voice activity: the best \eot{} rules hold a 0.41\,s timeout until the other speaker has been active, and add an overlap trigger and a 2.0\,s fallback (Appendix~\ref{app:rules}). Adding VAP to the rules does not change held-out recall (0.979 for \eot{} with and without VAP; 0.987 to 0.988 for \intr{}), but lowers the median \eot{} latency from 633 to 375\,ms. Under this scoring, the predictive model mainly reduces latency, which is not ranked, and the leaderboard cannot distinguish a good turn-taking predictor from a well-tuned set of reactive rules.

%-------------------------------------------------------------------------------
\section{A stricter event-based variant}
\label{sec:variant}

A natural response is to tighten the event-based scoring while keeping its format. We analyse a variant that combines several obvious repairs. For \eot{}, only \emph{clean} turn ends are scored, where the other speaker is silent at the turn end and for 0.3\,s after it; the window closes at the other speaker's next onset, and at most 1\,s after the turn end; only the first \eot{} prediction after the start of $S$'s turn counts, so a prediction at an earlier pause is a premature miss; credit decreases linearly from 1 at zero latency to 0 at 1\,s (latency-weighted recall, LWR); and both the pause false-positive rate (0.15) and the share of $S$'s turn segments longer than 0.5\,s with a prediction more than 0.5\,s before their end (0.30) are capped. For \intr{}, the first prediction after the onset counts, with credit falling to 0 at 0.5\,s, and the backchannel false-positive rate is capped at 0.15.

\paragraph{Scores under the variant.} Only 19\% of the \eot{} positives are clean turn ends. Held-out \eot{} LWR is 0.063 for rules, 0.094 for VAP with the threshold rule, 0.127 for VAP's first threshold crossing after each offset, and 0.171 for rules + VAP; for \intr{}, it is 0.029, 0.108, 0.126 and 0.182. About 37--43\% of clean turn ends are lost because the system fired at an earlier pause in the same turn. The variant removes the reactive shortcuts, but because only the first prediction counts, a single early prediction causes a miss for the whole turn.

\paragraph{Asymmetric filtering of the classes.} The variant filters positives and negatives differently. By construction, no clean turn end has other-speaker sound in its first 0.3\,s, but 46\% of the scored mid-turn pauses do (mostly backchannels), and 26\% are shorter than 0.3\,s (Appendix~\ref{app:cues}). Suppressing \eot{} predictions unless both speakers are silent therefore costs no positives but removes many false positives. This voice-activity gate raises the \eot{} LWR of the VAP threshold rule from 0.099 to 0.202 (in-sample, with only the threshold re-tuned), without any change to the model. The gain comes from the class selection, not from better prediction.

%-------------------------------------------------------------------------------
\section{A decision-point protocol}
\label{sec:decision}

We propose to evaluate turn-taking at fixed decision points, in the spirit of earlier shift/hold evaluations \citep{ekstedt2022vap}, but defined on the TurnBench annotations and applied to both tasks. The protocol has four principles. (1)~\textbf{Fixed decision time:} the output is read at a fixed offset $d$ after an observable anchor (the speaker's offset for \eot{}, the listener's onset for \intr{}), so the system cannot choose when to decide. (2)~\textbf{The same filter for both classes:} for \eot{}, both speakers must be silent until $t+d$; for \intr{}, both must still be vocal at $o+d$, which also prevents inferring an interruption from the speaker's reaction, which a deployed system, being the speaker, would not observe. (3)~\textbf{Continuous outputs at hidden points:} systems submit per-frame probabilities, in the format TurnBench already uses for its development sweep, and the scorer reads them at decision points that can remain private. (4)~\textbf{Threshold-free metrics:} AUC is the primary metric, and calibration is measured separately by balanced accuracy at a threshold declared on development data.

\paragraph{EOT items.} We take all TurnBench \eot{} positives (shifts) and the onsets of all scored mid-turn pauses (holds), and keep an item only if no annotated vocal event of either speaker overlaps the first 200\,ms after the offset. This yields 872 items in 37 conversations: 373 shifts (20\% of the \eot{} positives) and 499 holds (47\% of the pauses), with similar median remaining silence (0.56\,s and 0.54\,s). The score is the probability that $S$'s turn is ending, read at $t+d$ for $d \in \{0, 200\}$\,ms on the same items. A later point needs its own items: on these, the next vocal event comes before $+500$\,ms in 45\% of shifts and 48\% of holds, so reading them at $+500$\,ms would reveal the outcome. For $d = 500$\,ms we therefore keep the 462 items (201 shifts, 261 holds) with at least 500\,ms of mutual silence.

\paragraph{INT items.} We take the onsets of all TurnBench interruptions (positives) and backchannel and non-content sounds (negatives) of listener $X$ that occur while the other speaker holds a turn segment (333 and 3293). At $d \in \{0, 200, 500\}$\,ms, an item is kept if both speakers are still vocal at $o+d$. The score is the probability that $X$ is taking the floor.

\paragraph{Metrics and baselines.} We report AUC and balanced accuracy at a threshold selected on one half of the conversations and evaluated on the other (means over 200 splits). As model-free baselines we use the duration of $S$'s last turn segment (\eot{}) and the time elapsed in the speaker's turn segment at the listener's onset (\intr{}). We also train a logistic regression (L2) on voice-activity features of both speakers, from Silero's speech probabilities or their binarised version, with the same split-half procedure.

\begin{table*}[t]
\centering
\small
\begin{tabular}{lcccccc}
\toprule
 & \multicolumn{3}{c}{\eot{}} & \multicolumn{3}{c}{\intr{}} \\
\cmidrule(lr){2-4}\cmidrule(lr){5-7}
 & $+0$\,ms & $+200$\,ms & $+500$\,ms & $+0$\,ms & $+200$\,ms & $+500$\,ms \\
\midrule
Items (pos/neg) & 373/499 & 373/499 & 201/261 & 333/3293 & 333/3191 & 311/2825 \\
\midrule
No model (segment duration) & 0.58 & 0.58 & 0.56 & 0.53 & 0.53 & 0.54 \\
Binary VAD, last 0.5\,s & 0.52 & 0.63 & 0.56 & 0.57 & 0.57 & 0.73 \\
Binary VAD, last 5\,s & 0.66 & 0.71 & 0.69 & 0.59 & 0.60 & 0.74 \\
Prob.\ VAD, last 0.5\,s & 0.54 & 0.70 & 0.66 & 0.59 & 0.75 & 0.80 \\
Prob.\ VAD, last 5\,s & 0.67 & 0.74 & 0.71 & 0.62 & 0.75 & 0.80 \\
VAP & 0.73 & \textbf{0.80} & \textbf{0.82} & 0.60 & \textbf{0.76} & \textbf{0.87} \\
\midrule
VAP, balanced accuracy & 0.67 & 0.74 & 0.72 & 0.58 & 0.73 & 0.81 \\
\bottomrule
\end{tabular}
\caption{Decision-point evaluation on the development set: held-out AUC (balanced accuracy in the last row), mean over 200 splits into 19 training and 19 test conversations. \eot{} items at $+500$\,ms have at least 0.5\,s of mutual silence (on these, VAP reaches 0.72 at $+0$\,ms and 0.78 at $+200$\,ms). ``No model'': segment duration (\eot{}) or time elapsed in the speaker's segment (\intr{}), in the direction that is better on the training half. VAD rows: logistic regressions on voice-activity features of both speakers, from Silero speech probabilities (``Prob.'') or after causal binarisation with Silero's default settings (``Binary''); ``last 0.5\,s'': means over the last 0.1, 0.25 and 0.5\,s, maxima over the last 0.25 and 0.5\,s, and the latest frame; ``last 5\,s'': these and the means over the last 1, 2 and 5\,s.}
\label{tab:decision}
\end{table*}

\paragraph{Duration and current voice activity.} The duration cues are close to chance (AUC 0.58 for \eot{} and 0.53 for \intr{}; Table~\ref{tab:decision}), and so is binary voice activity in the last 0.5\,s at the \eot{} offset (0.52) and for \intr{} (0.57 at $+0$ and $+200$\,ms): the identical filter removes the cue of who is currently speaking. VAP reaches 0.80 for \eot{} and 0.76 for \intr{} at $+200$\,ms.

\paragraph{Recent history and speech probabilities.} For \eot{}, adding the speakers' recent history raises the AUC at the offset from 0.52 to 0.66 with binary input (0.54 to 0.67 with probabilities): how much the speakers have recently talked predicts whether a pause is a shift. This may partly reflect how TurnBench derives its negatives, which lie inside turns that continue by construction (Appendix~\ref{app:negatives}). Speech probabilities also carry information that binary voice activity does not. For \intr{}, the last 0.5\,s reaches 0.75 at $+200$\,ms with probabilities, close to VAP, against 0.57 when binarised: the probability partly reflects the type of sound the listener makes, such as words versus laughter or a short ``mm''. For \eot{}, it rises from 0.54 at the offset to 0.70 at $+200$\,ms, reflecting sound after the annotated offset: at $+200$\,ms, the speaker is still detected as active in 35\% of holds but only 7\% of shifts. VAP remains ahead for \eot{} (0.80 against 0.74 at $+200$\,ms) and is about level for \intr{} (0.76 against 0.75).

\paragraph{Results by decision time.} For \eot{}, VAP's held-out balanced accuracy is already 0.67 at the offset, before any silence has been observed, and 0.74 at $+200$\,ms. For \intr{}, it rises from 0.58 at the listener's onset to 0.73 after 200\,ms of listener speech: whether a sound is an interruption becomes apparent as it unfolds. At $+500$\,ms, the \intr{} voice-activity baseline rises from the listener's sound alone; the speaker's voice activity stays close to chance (0.56), so the speaker's reaction to the listener does not inform the score.

\paragraph{Effect of item selection.} If holds are taken from TurnBench's mid-turn pauses without requiring mutual silence (and shifts from turn ends with at least 0.3\,s before the other speaker's next turn), VAP's held-out balanced accuracy at $+200$\,ms drops from 0.74 to 0.65. With an independent definition of decision points from all annotated vocal activity (silences of at least 0.3\,s ended by a turn-segment start; 251 shifts and 389 holds), VAP reaches 0.67 and 0.74 at $+0$ and $+200$\,ms, as with our items.

\paragraph{Calibration.} At the default threshold of 0.5, VAP predicts shifts and interruptions far too rarely (recall 0.06--0.39), and its best thresholds lie between about 0.05 and 0.4.

%-------------------------------------------------------------------------------
\section{Suggestions for turn-taking benchmarks}
\label{sec:discussion}

The problems we found in TurnBench arise from general design choices: what is scored, how items are selected, which metrics are used, and what a system can observe. We summarise our findings as suggestions for designing turn-taking benchmarks. They are drawn from one benchmark, one dataset and one predictive model, and should be read as lessons from this case rather than as validated rules.

\paragraph{What is scored.} A dialogue system has to decide whether to take the turn when the user falls silent, and whether to yield when the user starts speaking, before the outcome is observable. A benchmark should therefore read a system's output before the outcome is known, and leave out events where it already is, such as turn ends where the other speaker is already speaking. Event-based scoring with long windows instead rewards detecting events after they have happened (Sections~\ref{sec:vulnerabilities}--\ref{sec:experiments}).

\paragraph{Item selection.} Any criterion that is used to select one class but not the other can become a shortcut: in the stricter variant, a voice-activity gate doubles VAP's score (Section~\ref{sec:variant}). Comparing the distribution of model-free cues, such as durations and current voice activity, between the classes reveals such asymmetries.

\paragraph{Decision time and coverage.} Reading outputs at the anchor itself ($+0$\,ms) measures how early a model knows, without a latency-weighting scheme; a point near the typical gap between turns ($+200$\,ms) measures the decision a responsive system has to make. A later point separates a predictive model more clearly from voice activity, but on fewer and less typical items. For \eot{} on pauses of at least 0.5\,s, VAP's lead over the probabilistic last-5\,s baseline grows from 0.08 at $+200$\,ms (0.78 against 0.70) to 0.11 at $+500$\,ms (0.82 against 0.71). For \intr{}, VAP is about level with that baseline at $+200$\,ms (0.76 against 0.75) but ahead at $+500$\,ms (0.87 against 0.80). For \eot{}, however, the items must be silent until $+500$\,ms, so the set shrinks from 872 to 462, loses the quick exchanges that matter most for a responsive system, and gives less precise estimates (5--95\% range of VAP's AUC 0.77--0.87, against 0.77--0.83 at $+200$\,ms). We therefore see $+200$\,ms as the main decision point and $+500$\,ms, on its own items, as a complementary measure of how much a model gains from listening longer. Since decision points cover only part of the annotated events (here 20\% of the \eot{} positives and 47\% of the pauses), benchmarks should report this coverage.

\paragraph{Baselines.} For event-based scoring, rules on voice activity, selected on held-out data, show what can be reached without prediction. For decision points, a voice-activity classifier should be reported with and without the speakers' recent history, and with binary and probabilistic input, since recent talk time and speech probabilities remain informative where current voice activity is not. Models should be compared with these baselines rather than with chance.

\paragraph{Metrics.} A hard false-positive ceiling, with thresholds tuned on public labels, rewards fitting the ceiling, and balanced accuracy at a fixed threshold conflates discrimination with calibration. AUC computed by the scorer should be the primary metric, with balanced accuracy at a threshold declared on development data as a secondary measure.

\paragraph{What decision points do not measure.} Decision points in mutual silence do not measure whether a system could have taken the turn while the user was still speaking. Even for full-duplex systems, however, it seems reasonable to assume that the system waits for mutual silence before taking the turn. The exceptions are backchannels and the system deliberately interrupting the user, which are different kinds of events and need their own labels and metrics. Nor do decision points measure when a system would actually respond; if event-based scoring is kept alongside, it should report high latency percentiles and the number of predictions per event, with every false positive counted.

\paragraph{Label derivation.} TurnBench's \eot{} negatives are derived from the turn segmentation and are biased towards longer pauses (Appendix~\ref{app:negatives}). Such derivations should be documented, and their effect on simple cues checked.

\paragraph{Observed outcomes versus possible ones.} Decision points are labelled by what the speakers did, not by what would have been appropriate. A pause at a transition-relevance place may be followed by a hold because the listener chose not to take the turn, and a shift may follow a pause in which the speaker had not finished. A model that correctly detects a completion point, or correctly predicts that the speaker will continue, is then penalised, so even a perfect model would not reach an AUC of 1. Human judgements of transition relevance at the decision points, collected from several annotators as in studies of turn-end projection \citep{deruiter2006projecting,umair2024llms}, would give an estimate of this ceiling and graded labels that separate a model's errors from the speakers' choices.

\paragraph{Causality.} Per-frame probabilities do not ensure that a model only used past audio. Distributing the test set as audio segments that end at the decision points prevents accidental lookahead; running submitted models on the organisers' side is the only full guarantee.

\paragraph{TurnBench's response.} The TurnBench authors have added a notice describing these issues to the leaderboard\footnote{\url{https://turnbench.sesame.com/\#scoring-notice}, accessed 2 December 2026.} and have adopted the decision-point protocol as TurnBench v2, keeping the current leaderboard unchanged as a legacy track; the v2 scorer and the development decision points are public.\footnote{\url{https://github.com/SesameAILabs/turnbench/blob/main/docs/V2.md}, accessed 3 December 2026.} TurnBench v2 scores \eot{} and \intr{} at $+200$\,ms with the same filter for both classes, at hidden test points, from per-frame probabilities of models declared causal. It ranks by AUC, and also reports results at $+0$ and $+500$\,ms and balanced accuracy at a declared threshold. It adds an official voice-activity-only baseline of the TurnBench authors' own design (distinct from the baselines in Section~\ref{sec:decision}), and reports, without ranking, how often a system would fire while the speaker is still mid-sentence. The TurnBench authors will also revise their paper and invite current submitters to resubmit per-frame probabilities for v2. Following our results, v2 computes $+500$\,ms \eot{} scores on items that are silent until $+500$\,ms; we also suggest that the voice-activity baseline be reported with and without the speakers' recent history. TurnBench v2 uses our item definitions: its development items match those in Table~\ref{tab:decision} in every column, while its leaderboard scores come from the test set.

%-------------------------------------------------------------------------------
\section*{Limitations}

Our own results are on the TurnBench development set, since test labels are private; the test-set figures for the rules come from the TurnBench authors' reproduction, and the leaderboard comparison relies on published test scores. We evaluate one predictive model (the TurnBench VAP baseline, used via its published probabilities); stronger models may show larger differences between the protocols, and our suggestions for benchmark design rest on this single case. The stricter variant in Section~\ref{sec:variant} is one natural combination of repairs; other variants could avoid some of the problems we identify, although the asymmetry problem applies to any scheme that filters positives and negatives differently. The decision points are derived from the annotations rather than from voice activity detection, and for \intr{} the check that the speaker is still talking relies on annotated segments, which may cover short acoustic gaps. Our labels also record what the speakers did rather than where a turn could have ended (Section~\ref{sec:discussion}), so the AUCs we report have an unknown ceiling below 1. Finally, our rules were designed with knowledge of the scoring and refined on the development set; this was intended, but it means that the rule-only results should be read as an upper bound on what reactive cues can achieve, not as a proposal for a turn-taking system.

\section*{Disclosure and code availability}

We reported these issues to the TurnBench authors on 25 October 2026 and shared a draft of this paper with them before posting. They confirmed the issues on 27 October 2026, after reproducing them on the development and test sets, and, on 25 November 2026, added a notice to the leaderboard that credits our analysis; they also agreed to our presenting TurnBench v2 as their response (Section~\ref{sec:discussion}). The code is available at \url{https://github.com/gabriel-skantze/turnbench-shortcuts}.

\bibliography{refs}

\appendix
\section{Rules and parameters}
\label{app:rules}

\paragraph{Rules.} The \eot{} rules for speaker $S$ open an episode when $S$ stops speaking and commit a prediction whenever one of the following triggers is met, each at most once per episode: a silence timeout; the other speaker having spoken continuously for a minimum time; and a later fallback timeout. The episode ends when $S$ resumes speaking for a minimum time. An overlap trigger also commits a prediction for $S$ once the other speaker has spoken continuously for a minimum time, even if $S$ has not stopped, provided that $S$ spoke shortly before. The other speaker's voice activity can be binarised with separate parameters, and the other-speaker trigger can optionally fire again for each new stretch of the other speaker's speech. Finally, the silence timeout can be held while $S$ appears to keep the floor: it then fires only once the other speaker has been vocally active at some point since shortly before $S$ stopped, or, optionally, once a maximum hold time has passed. The \intr{} rules for listener $X$ fire when $X$ has vocalised for a minimum duration (measured over voiced frames or over the span, with short gaps bridged), optionally only if the other speaker held the floor at $X$'s onset, with a refractory period and an optional second prediction. The single-value baselines use one \eot{} timeout (0.1--3.0\,s) or one \intr{} duration threshold (0.1--2.0\,s), with Silero's default voice-activity settings. After a first sweep, we added the overlap trigger, the separate voice-activity parameters for the other speaker, the re-arming option and the floor hold.

\paragraph{Voice activity.} Silero VAD v5 per channel, 32\,ms frames, binarised causally: onset threshold (0.3--0.8), offset threshold 0.05--0.3 below it (at least 0.05), hangover (0--0.4\,s) and minimum speech duration (0.03--0.25\,s). The single-value baselines use Silero's defaults (0.5, 0.35, 0.1\,s, 0.25\,s).

\paragraph{\eot{} rules for speaker $S$.} Silence timeout (0.1--1.5\,s, off with probability 0.15); other-speaker trigger (0.05--1.2\,s, off with probability 0.15; at least one of the two is on); fallback timeout (from 0.2\,s after the timeout, at least 0.6\,s, up to 3.0\,s, on with probability 0.6); minimum resumed speech that ends the episode (0.05--0.6\,s); overlap trigger (0.1--1.5\,s of continuous other-speaker speech, on with probability 0.6), which requires $S$ to have been active within 0.5--3.0\,s before the other speaker's onset or since; separate voice-activity parameters for the other speaker, drawn from the same ranges (probability 0.5); re-arming of the other-speaker trigger for each new stretch of the other speaker's speech (probability 0.5); and a floor hold of the silence timeout (probability 0.8), under which the timeout fires only once the other speaker has been active within 0--3\,s before $S$'s offset or since, or, with probability 0.5, once a maximum hold time has passed (from 0.2\,s after the timeout, at least 0.6\,s, up to 3.0\,s).

\paragraph{\intr{} rules for listener $X$.} Minimum duration (0.1--2.0\,s), measured over voiced frames or over the span; gap bridging (0--0.5\,s); floor requirement with probability 0.7, with a hold tolerance (0.2--3.0\,s); refractory period (0--1\,s); a second prediction after a further 0.2--1.5\,s with probability 0.3.

\paragraph{VAP trigger.} Commit when $1-p_\text{now}(S)$ (\eot{}) or $p_\text{now}(X)$ (\intr{}) exceeds a threshold (0.5--0.98) within a window starting 0 or 0.1\,s and ending 0.5, 1.0 or 1.5\,s after $S$'s offset or $X$'s onset. For \intr{}, the VAP trigger replaces the duration rule with probability 0.5.

All values are sampled uniformly within these ranges.

\paragraph{The best \eot{} rules.} The best in-sample \eot{} rules use a 0.41\,s silence timeout that is held until the other speaker has been vocally active at some point since 1.4\,s before $S$ stopped, an overlap trigger and a 2.0\,s fallback. The held timeout first detects 84\% of the detected turn ends, the overlap trigger 13\% and the fallback 3\%. Nearly all detections thus depend on the other speaker's voice activity, and when the other speaker stays silent, these rules predict a turn end only after 2\,s.

\section{Cues in the stricter variant}
\label{app:cues}

Table~\ref{tab:asym} compares simple cues across the classes of the stricter variant (Section~\ref{sec:variant}). Positives are filtered on these cues but negatives are not, so the cues separate the classes perfectly in one direction. With the voice-activity gate, the VAP threshold rule also fires less often mid-sentence (0.16 against 0.29 of turn segments). Apart from the \intr{} rules, the settings selected under the variant meet its ceilings in only 48--64\% of the held-out splits.

\begin{table}[ht]
\centering
\small
\setlength{\tabcolsep}{3pt}
\begin{tabular}{lcccc}
\toprule
Item set (dev) & $n$ & \shortstack{Vocal at\\onset} & \shortstack{Sound\\$\le$ 0.3\,s} & \shortstack{Silence\\$< 0.3$\,s} \\
\midrule
Mid-turn pauses ($-$) & 1063 & 0.36 & 0.46 & 0.26 \\
Clean turn ends ($+$) & 359 & 0.00 & 0.00 & 0.00 \\
All \eot{} positives & 1904 & 0.68 & 0.81 & -- \\
\bottomrule
\end{tabular}
\caption{Share of items with simple, model-free cues: the other speaker is vocal at the onset, other-speaker sound occurs within the first 0.3\,s, and the silence is shorter than 0.3\,s.}
\label{tab:asym}
\end{table}

\section{How TurnBench's negatives are derived}
\label{app:negatives}

TurnBench's \eot{} negatives are not annotated as such but derived from the turn segmentation. Of 1272 consensus pause candidates on the development set, 1063 (84\%) become scored negatives; the remaining 209 are removed because they start inside a disputed region. When we apply the same rule to each individual annotator's segmentation, 89--93\% of each annotator's within-turn gaps match a consensus pause. The annotations therefore provide a usable source of holds. Very short within-turn pauses are rarely annotated as separate segments, however (only 4\% of scored pauses are shorter than 0.1\,s), so the holds are biased towards longer pauses.

\end{document}